%% file: main.tex
\documentclass[conference,10pt,letterpaper]{IEEEtran}
\usepackage[T1]{fontenc}
\usepackage{amsmath,amssymb}
\usepackage{graphicx}
\usepackage{stfloats}
\usepackage{caption}
\usepackage{xcolor}
\usepackage{booktabs}
\usepackage[hidelinks]{hyperref}
\hypersetup{pdftitle={A Tile-Based Sparse Grouped-Query Attention Accelerator for Long-Context LLMs},pdfauthor={Guowei Zhu},pdfsubject={},pdfkeywords={}}
\title{A Tile-Based Sparse Grouped-Query Attention Accelerator for Long-Context LLMs}
\author{\IEEEauthorblockN{Guowei Zhu}
\IEEEauthorblockA{Fudan University\\
Email: 23110240155@m.fudan.edu.cn}}

\begin{document}
\maketitle

\begin{abstract}

Grouped-query attention (GQA) reduces LLM KV-cache overhead via KV-head sharing, but conventional head-centric sparse-attention accelerators underutilize cross-head data reuse. We propose THiS: a tile-based hierarchical sparse GQA algorithm and accelerator. Tile-major execution supports independent per-head pruning and on-demand cross-head K reuse. Online-updated attention-score maxima enable in-tile block-level filtering and progressive token pruning. High-bit QK partial sums guide token pruning and are reused for full-score computation, reducing memory traffic and computation. THiS-Acc shares cross-stage computation, memory-access, and pruning-control resources; per-head state management enables efficient tiled execution. THiS achieves 10.91$\times$ speedup and 17.26$\times$ higher energy efficiency over Sanger.
\end{abstract}

\input{sections/01-introduction}
\input{sections/02-background}
\input{sections/03-algorithm}
\input{sections/04-architecture}
\input{sections/05-evaluation}
\input{sections/05-hardware-performance}
\input{sections/06-conclusion}

\IEEEtriggeratref{13}
\bibliographystyle{IEEEtran}
\bibliography{references}
\end{document}

%% file: sections/01-introduction.tex
\section{Introduction}\label{sec:introduction}

Attention is fundamental to large language models (LLMs),
but growing context lengths increase computation and memory
traffic during autoregressive decoding.
Each decoding step accesses the historical key--value (KV)
cache, making data movement a major bottleneck in
long-context inference~\cite{ribar2024sparq}.
Grouped-query attention (GQA)~\cite{gqa} allows multiple
query heads to share a KV head, reducing KV-cache storage
and bandwidth requirements.
Nevertheless, even with GQA, long-context decoding still
requires substantial historical KV accesses, making further
reductions in redundant attention computation and off-chip
memory traffic essential.

Fine-grained sparse attention skips low-importance tokens,
reducing unnecessary QK computation and KV accesses while
preserving token-level selection flexibility~\cite{tang2024quest,lin2025twilight}.
Existing sparse attention accelerators have explored
various approaches to improving attention efficiency~\cite{sanger,energon,spatten,pade}.
However, because query heads exhibit different token-level
sparsity patterns, existing fine-grained sparse accelerators
commonly organize pruning and computation separately for
each head.
\textbf{Limitation.}
Such head-centric execution leads to redundant accesses
to shared K data, limiting cross-head reuse and the
memory-access benefits of sparsity.

\textbf{Key Observation.}
As shown in Fig.~\ref{fig:observations}(a), query heads sharing a KV
head exhibit different token-level sparsity patterns but
substantially overlapping K access sets, enabling
cross-head reuse without enforcing identical sparse
selections.
\textbf{Motivation.}
Limited on-chip SRAM makes whole-context, head-wise
pruning impractical for long-context attention.
We therefore adopt \textbf{tile-major attention execution}
to exploit cross-head K reuse within each tile.
This requires an algorithm that supports online pruning
during tile execution and a corresponding hardware
architecture that shares computational resources across
processing stages.

Beyond tile-level data reuse, we exploit QK computation
reuse to reduce fine-grained pruning overhead.
\textbf{Auxiliary Optimization 1.}
Our \textbf{Token-Level Pruning} uses high-order Q/K
partial sums to prune low-contribution tokens and reuses
them to complete full INT8 QK scores for surviving tokens,
reducing redundant computation and unnecessary low-bit
K accesses.
\textbf{Auxiliary Optimization 2.}
Token-level pruning still incurs high-bit data loading
and computation for numerous candidates.
We therefore adopt \textbf{Block-Level Filtering}, which
uses block representatives to coarsely eliminate
unimportant blocks before token-level pruning, reducing
subsequent high-bit computation and memory accesses.

To realize these optimizations, we propose
\textbf{THiS (Tile-Based Hierarchical Sparse GQA)},
an algorithm--architecture co-design framework
for efficient sparse GQA execution.
The main contributions are summarized as follows:

\begin{enumerate}

\item \textbf{THiS algorithm.}
THiS exploits overlapping K accesses across query heads through
tile-based hierarchical sparse GQA while preserving independent
pruning decisions. During tile-major attention execution,
online-updated score maxima guide block-level filtering and
token-level pruning, with per-head states maintained across head
and tile switches. High-bit partial sums are reused to compute full
scores, reducing redundant memory accesses and computation.

\item \textbf{Unified accelerator.}
We design THiS-Acc, which shares computation, memory-access, and
pruning-control resources across block-level filtering and token-level
pruning, supporting high-bit partial-sum reuse. Additional tile-level
scheduling and control logic enable on-demand cross-head K reuse and
efficient per-head state switching during tile-major execution.

\item \textbf{Evaluation.}
We evaluate THiS on seven LongBench tasks using ChatGLM3-6B-32K. Experiments
demonstrate that THiS achieves 10.91$\times$ speedup and
17.26$\times$ higher energy efficiency over Sanger.

\end{enumerate}

%% file: sections/02-background.tex
\section{Background and Motivation}\label{sec:background}

\subsection{Grouped-Query Attention}

Attention computes query--key dot products, applies
Softmax, and aggregates the corresponding values~\cite{vaswani2017attention}.
During autoregressive decoding, each new query accesses
historical keys and values in the KV cache, with
computation and data-access costs growing with context
length.

Grouped-query attention (GQA) groups multiple query
heads under a shared KV head~\cite{gqa}.
Each head scores shared K with its own Q and
independently aggregates shared V, reducing KV-cache
storage versus separate per-head K/V tensors while
enabling cross-head reuse~\cite{nsa}.

\subsection{Sparse Attention and Its Limitations}

Sparse attention exploits nonuniform attention-score
distributions to skip low-contribution tokens, reducing computation
and KV accesses. Existing methods identify candidate tokens through
lightweight mechanisms, such as predefined sparsity patterns,
auxiliary predictors, approximate scores, or historical attention
statistics~\cite{sanger,ribar2024sparq,h2o,li2024snapkv}.
Numerous accelerators~\cite{sanger,energon,spatten,pade} exploit this mechanism.
However, different query heads exhibit distinct
fine-grained sparsity patterns, and these accelerators
mainly organize pruning and execution per head,
leading to redundant K accesses in GQA.

One approach to optimizing GQA~\cite{pade} processes
multiple query heads in parallel to share K accesses. However,
execution remains head-centric, with each head independently completing
its sparse attention computation. Divergent token selections can cause
execution stalls; parallel processing requires duplicated auxiliary
units or incurs contention over shared resources; fixed
head-level parallelism can cause resource underutilization or
additional execution rounds across different GQA group sizes.

At the algorithm level, sparse GQA methods share
group-wise selections~\cite{nsa,msa} or merge per-head selections
for cross-head reuse~\cite{lin2025twilight}. Shared selection restricts
head-specific sparsity, whereas unions require coordinating per-head
results to organize fine-grained shared K accesses. Neither approach
directly integrates independent online pruning with tile-level on-demand
K reuse.

\subsection{Key Observations}

\textbf{1) Core Observation: Substantial Cross-Head
Request Overlap Persists under High Sparsity.}

\begin{figure}[!t]
\centering
\includegraphics[width=\columnwidth]{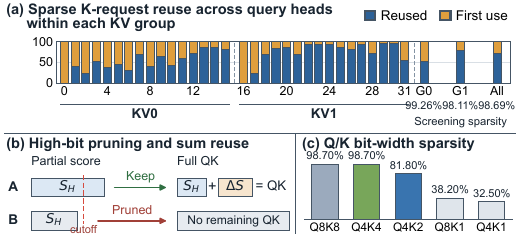}
\caption{Key observations. (a) and (c) are evaluated on ChatGLM3/MF-en using THiS under a 1~pp quality-loss constraint.}
\label{fig:observations}
\end{figure}

As shown in Fig.~\ref{fig:observations}(a), query heads
sharing a KV head exhibit similar sparse K access
patterns despite independent token selections.
On average, only 1.31\% of tokens are retained per query head, and
71.48\% of retained K requests can be reused across query
heads, reducing unique K accesses to 6.00\% of dense
shared-K demand.
This overlap enables further reductions in physical
memory accesses beyond per-head sparsity without
enforcing identical pruning decisions.
Therefore, substantial cross-head reuse potential remains
even with fine-grained token-level sparsity.

\textbf{2) Auxiliary Observation: High-Bit Q/K
Information for Pruning and Computation Reuse.}

High-order Q/K bits enable early pruning, with partial
sums reusable in subsequent pruning stages and full
QK computation.
Fig.~\ref{fig:observations}(c) shows that Q4$\times$K4 achieves
high pruning effectiveness, demonstrating the value
of the upper four Q/K bits.
Q4$\times$K2 remains effective, whereas Q4$\times$K1
and Q8$\times$K1 prune substantially fewer tokens
(98.70\%, 81.80\%, 32.50\%, and
38.20\% sparsity, respectively).
For common 128-dimensional heads, a single-token
1-bit K segment contains only 128 bits, half of a
256-bit HBM2 pseudo-channel burst~\cite{asifuzzaman2021hbm},
while irregular sparse accesses hinder coalescing.
Therefore, to fully exploit high-bit pruning capability
and partial-sum reuse, we adopt Q4$\times$K2 as the
initial computation granularity.

%% file: sections/03-algorithm.tex
\section{Algorithm}\label{sec:algorithm}

\begin{figure*}[!t]
  \centering
  \includegraphics[width=\textwidth]{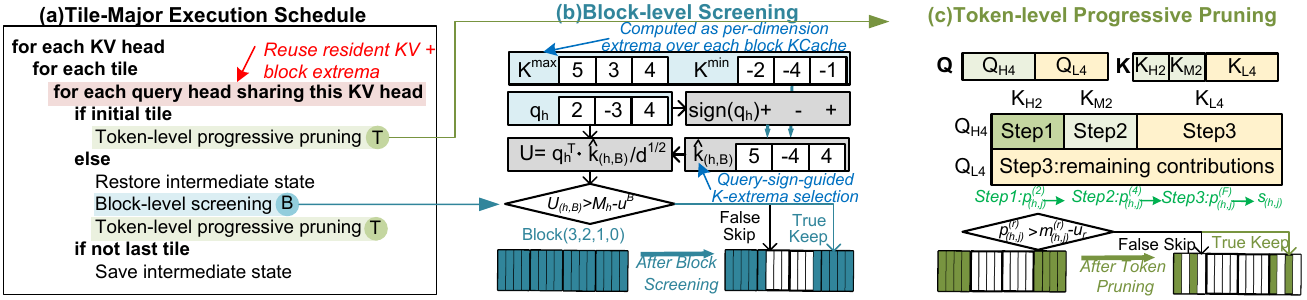}
  \caption{Overview of Tile-Based Sparse GQA.}
  \label{fig:overview}
\end{figure*}

We propose a tile-based sparse GQA pruning algorithm
combining tile-level cross-head K reuse, block-level filtering, and
token-level pruning, as illustrated in Fig.~\ref{fig:overview}.

\begin{table}[!t]
\centering
\caption{Notation used in the THiS algorithm.}
\label{tab:notation}
\footnotesize
\setlength{\tabcolsep}{3pt}
\begin{tabular}{@{}p{0.28\columnwidth}p{0.66\columnwidth}@{}}
\toprule
\textbf{Symbol} & \textbf{Meaning} \\
\midrule
$h,j,b$ & query-head, token, and block indices \\
$r\in\{2,4,F\}$ & token-screening stage \\
$p_{h,j}^{(r)}$ & stage-$r$ score of token $j$ \\
$m_h^{(r)}$ & running maximum at stage $r$ \\
$M_h$ & completed full-score maximum \\
$U_{h,b}$ & block upper-bound score \\
$\hat{k}_{h,b,i}$ & extrema-selected key element \\
$\mu_B,\mu_2,\mu_4,\mu_0$ & pruning margins \\
\bottomrule
\end{tabular}
\end{table}

\subsection{Block-Level Filtering and Token-Level Pruning}\label{sec:pruning}

\textbf{Token-Level Pruning with K-Partial-Sum Reuse.}
Under QKV-INT8 precision, Stage 1 computes
Q[7:4]$\times$K[7:6]. For surviving tokens, Stage 2 adds
Q[7:4]$\times$K[5:4] to obtain Q[7:4]$\times$K[7:4]. Stage 3 adds
Q[7:4]$\times$K[3:0] and Q[3:0]$\times$K[7:0] to reconstruct full
INT8 QK scores. At each stage, tokens are pruned based on the
corresponding scores, while partial sums are reused across stages to
avoid redundant computation.

Since a token's unnormalized softmax weight decays exponentially with its score gap below the maximum, we apply maximum-based pruning. 
As QK scores are generated tile by tile, the running maximum is updated online and used as the pruning reference.
Let \(p_{h,j}^{(r)}\) denote the score of token \(j\) in head \(h\) at stage \(r\in\{2,4,F\}\), and \(m_h^{(r)}\) the running maximum. As each score is generated, tokens satisfying the following condition are retained, after which the maximum is updated.

\begin{equation}
p_{h,j}^{(r)} > m_h^{(r)}-\mu_r,\quad
m_h^{(r)} \leftarrow \max(m_h^{(r)},p_{h,j}^{(r)}).
\label{eq:token}
\end{equation}

The margins \(\mu_2\), \(\mu_4\), and \(\mu_F=\mu_0\) control pruning aggressiveness: larger margins relax the retention condition and retain more tokens, whereas smaller margins prune more aggressively. At the final stage, \(p_{h,j}^{(F)}=s_{h,j}\) and \(m_h^{(F)}=M_h\), so final pruning uses the full INT8 QK scores.

\textbf{Block-Level Filtering.}
To reduce high-bit screening overhead, we construct a
representative key vector for each block and use its theoretical QK
score upper bound for block-level filtering.

Each block stores per-dimension K maxima and minima~\cite{tang2024quest}. We select the corresponding extrema according to the sign of each query component:

\begin{equation}
\hat{k}_{h,b,i}=
\begin{cases}
K^{\max}_{b,i},&q_{h,i}\geq 0,\\
K^{\min}_{b,i},&q_{h,i}<0.
\end{cases}
\label{eq:extrema}
\end{equation}

This selection independently maximizes the query-key product along each dimension, yielding the block upper-bound score (Fig.~\ref{fig:overview}(b)):

\[
U_{h,b}=\frac{q_h^\top\hat{k}_{h,b}}{\sqrt d}.
\]

Using the same maximum-minus-margin criterion as token pruning, we skip a block when

\begin{equation}
U_{h,b}\leq M_h-\mu_B,
\label{eq:block}
\end{equation}

where \(M_h\) is the maximum among completed full QK scores, updated online as scores are generated. Otherwise, the block's tokens remain eligible for token-level pruning.

\subsection{Tile-Based Sparse GQA Execution}

We adopt tile-major execution: query heads sharing the same KV head process the same tile sequentially before advancing to the next tile, as shown in Fig.~\ref{fig:overview}(a). Within each tile, loaded K data and block extrema remain resident for reuse by subsequent heads, while each head independently performs block-level filtering and token-level pruning using its own query. Across tiles, each head's stage-wise running maxima \(m_h^{(r)}\), online softmax state, and partial output are preserved.

\textbf{Initial tile.} Block-level filtering requires an initial maximum of full QK scores. Motivated by attention sinks at initial positions and recent-context locality~\cite{xiao2024streaming}, we first form a logical initial tile from up to 512 initial tokens and 512 most recent tokens to establish a high reference score early. Since no full-score reference is available yet, this tile bypasses block-level filtering and directly performs token-level pruning. As scores are generated at each stage, the initial tile updates the corresponding running maxima \(m_h^{(r)}\), with the final-stage maximum \(m_h^{(F)}=M_h\).

\textbf{Subsequent tiles.} The remaining context is organized
into tiles, each containing multiple blocks. For each subsequent tile,
\textbf{first, block-level filtering} applies~\eqref{eq:block}
using resident block extrema and the current \(M_h\) to obtain candidate
block IDs. Second, token-level pruning processes tokens in
the retained blocks using the method in Section~\ref{sec:pruning},
updating the stage-wise running maxima \(m_h^{(r)}\) online as QK scores
are generated and forwarding surviving tokens for output.

%% file: sections/04-architecture.tex
\begin{figure*}[!t]
  \centering
  \includegraphics[width=\textwidth]{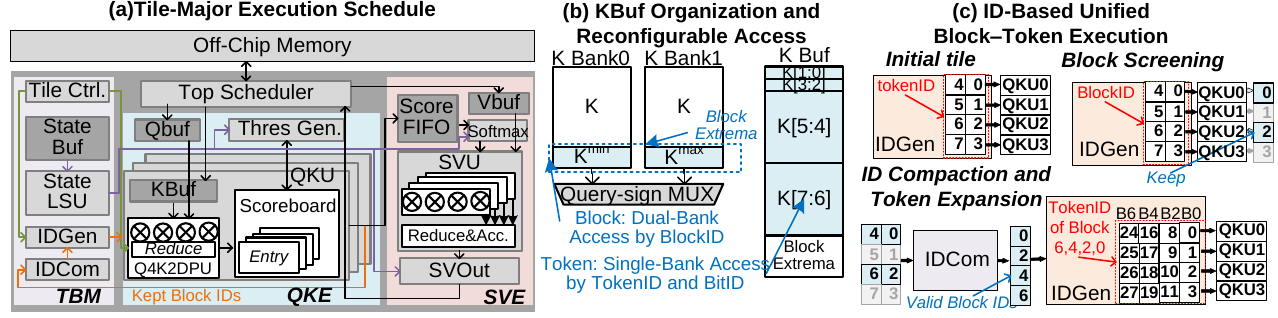}
  \caption{Hardware architecture of THiS-Acc.}
  \label{fig:architecture}
\end{figure*}

\section{Architecture}\label{sec:architecture}

\subsection{Overall Architecture and Dataflow}

THiS-Acc implements the sparse GQA algorithm in Section~\ref{sec:algorithm}, as shown in Fig.~\ref{fig:architecture}. The \textbf{QK Engine (QKE)} comprises multiple QKUs, each with a parallel Q4\(\times\)K2 multiply-accumulate datapath that reads Q bit segments from QBuf and task-ID-selected K bit segments from KBuf for progressive score accumulation. The Scoreboard stores partial sums and works with ThresGen to prune, forwarding retained full QK scores and Token IDs to ScoreFIFO. The \textbf{SV Engine (SVE)} applies online Softmax to retained scores from ScoreFIFO, loads corresponding V data into VBuf by Token ID, and uses the SVU for weighted multiplication, reduction, and accumulation, writing partial outputs to SVOut. The \textbf{Tile--Block Manager (TBM)} tracks execution via Tile Ctrl, loads and saves states through State LSU and StateBuf, and uses IDGen and IDCom to organize and supply execution-dependent task IDs to QKE. The Top Scheduler coordinates task execution and off-chip data transfers.

\subsection{Tile-Based Storage and State Management}

\textbf{KBuf Organization and Reconfigurable Access.} Each regular tile comprises multiple blocks. KBuf stores token K data and block-extrema metadata in separate address regions. K data is organized into 2-bit segments, with more KBuf capacity allocated to the high 4 bits as progressive pruning reduces low-4-bit accesses. Each 128-dimensional 2-bit K segment fits within a single HBM2 pseudo-channel burst. KBuf contains two reconfigurable banks. In Block mode, K maxima and minima are accessed by Block ID, with per-dimension selection controlled by a query-sign MUX; in Token mode, K segments are accessed by Token ID and precision stage. Both modes share storage and compute resources (Fig.~\ref{fig:architecture}(b)).
Upon entering a regular tile, block extrema are preloaded for reuse across query heads sharing the same KV head. Token K segments are loaded on demand: hits are served from KBuf, while misses are fetched and retained within the tile for reuse by subsequent heads.

\textbf{State Management and Switching.} StateBuf stores per-head pruning states (stage-wise reference maxima) and online Softmax states (maximum, exponential sum, and weighted-value accumulator). State LSU loads states before execution and saves them upon completion. Head switching requires draining in-flight PE tasks and pipelines, while varying pruning ratios and memory stalls cause PE load imbalance and tail idling. A tile is released only after all shared heads and associated backend operations complete.

\subsection{ID-Based Unified Block--Token Execution}

As shown in Fig.~\ref{fig:architecture}(c), IDGen distributes Token IDs evenly across QKUs during the initial tile. Each QKU processes its assigned tokens, while the Scoreboard tracks partial sums and stage progress and works with ThresGen to update pruning references online. For subsequent tiles, IDGen distributes Block IDs across QKUs, which read the corresponding block extrema and compute upper bounds, with the Scoreboard and ThresGen performing screening. IDCom removes invalid Block IDs and compacts the retained IDs, which IDGen then expands into global Token IDs and maps to QKUs. Each QKU processes its assigned tokens across all retained blocks within the tile without waiting for other blocks to finish. The same QKUs support token pruning in the initial tile and both block screening and token pruning in subsequent tiles, with outputs routed to different downstream units. Block screening forwards retained Block IDs to IDCom, while token pruning sends retained full QK scores and Token IDs to SVE.

\subsection{K-Partial-Sum Reuse and Pruning Control}

Each QKU employs parallel Q4\(\times\)K2 multipliers and an adder tree, accumulating bit-aligned partial products across stages. The Q4$\times$K2 datapath performs one operation in each of the first two stages and six in the final stage to complete full INT8 QK scores. The same multipliers are reused across stages, with the required K segments loaded on demand. Each QKU's Scoreboard buffers partial sums during progressive computation, with multiple entries tracking different in-flight tokens. When a token's data request is pending, other requests can be issued, and computation proceeds as soon as any requested data becomes ready, overlapping memory access and computation to hide latency.

Scoreboards across all QKUs send stage-wise partial scores to ThresGen, which updates maxima online and generates pruning thresholds using the corresponding margins. ThresGen broadcasts these thresholds to all Scoreboards, which compare arriving stage scores against them to prune tokens, allowing survivors to proceed to subsequent computation.

%% file: sections/05-evaluation.tex
\begin{table}[!t]
\centering
\caption{Model quality of THiS compared with dense QKV-INT8.}
\label{tab:model-quality}
\setlength{\tabcolsep}{1.5pt}
\renewcommand{\arraystretch}{1.0}
\footnotesize
\begin{tabular*}{\columnwidth}{@{\extracolsep{\fill}}l*{7}{c}@{}}
\toprule
& \multicolumn{7}{c}{ChatGLM3-6B-32K} \\
\cmidrule(lr){2-8}
\textbf{Configuration} & HQA & TREC & LCC & MF-en & NQA & TQA & PRe \\
\midrule
Dense QKV-INT8 & 54.21 & 79.00 & 57.42 & 46.72 & 27.63 & 86.57 & 99.00 \\
THiS & 54.32 & 79.00 & 57.25 & 46.88 & 28.83 & 86.56 & 98.50 \\
\bottomrule
\end{tabular*}
\end{table}

\section{Evaluation}\label{sec:evaluation}

\subsection{Experimental Setup}

\textbf{1) Benchmarks.} We evaluate ChatGLM3-6B-32K~\cite{chatglm3_32k} (32 query heads, 2 KV heads) on seven LongBench subsets~\cite{longbench}: HotpotQA (HQA), TREC, LCC, MultiFieldQA-en (MF-en), NarrativeQA (NQA), TriviaQA (TQA), and PassageRetrieval-en (PRe).

\textbf{2) Baseline.} We compare against Sanger~\cite{sanger}, which employs low-bit prediction. Sanger and THiS-Acc use the same technology, SRAM capacity, and HBM bandwidth, with area-normalized compute resources and sparsity determined under the same quality-loss constraint. Both designs use QKV-INT8 precision.

\textbf{3) Hardware Implementation.} We implement THiS-Acc in Chisel~\cite{chisel} and synthesize the RTL using Synopsys Design Compiler~\cite{synopsysdc} with a TSMC 28 nm standard-cell library at 800 MHz to estimate area and power. The area and power of on-chip SRAM buffers are obtained using Synopsys Memory Compiler. We configure 364 KB of on-chip SRAM and 32 64-bit HBM2 pseudo-channels at 2 Gb/s per pin (512 GB/s peak), assuming 4 pJ/bit for HBM reads and writes. DRAMSim3~\cite{dramsim3} models HBM access latency, while a cycle-accurate simulator evaluates attention execution. We use 4K-token tiles and 64-token blocks. THiS-Acc has a total area of 4.35~mm$^2$ and a total power of 1679.54~mW.

\subsection{Algorithmic Performance}

ChatGLM3 uses a single set of pruning margins \((\mu_0,\mu_B,\mu_4,\mu_2)\) shared across tasks. We select 128 samples from NQA as a calibration set and search under a 1~pp quality-loss constraint. To reduce joint search overhead, we progressively calibrate the margins in the order \(\mu_0 \rightarrow \mu_B \rightarrow \mu_4 \rightarrow \mu_2\). Table~\ref{tab:model-quality} compares our method with dense QKV-INT8, showing comparable model quality on most tasks.

\begin{figure*}[!t]
\centering
\begin{minipage}[t]{.60\textwidth}\centering
\begin{minipage}[t]{.665\linewidth}\centering
\includegraphics[width=\linewidth]{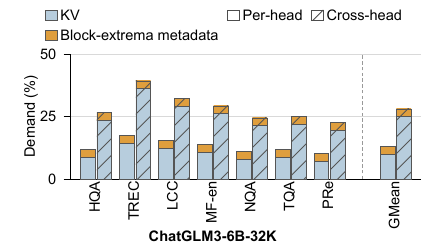}\par
\end{minipage}\hspace{0pt}%
\begin{minipage}[t]{.333\linewidth}\centering
\includegraphics[width=\linewidth]{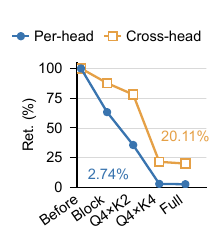}\par
\end{minipage}
\captionof{figure}{(a) Per-head and cross-head data demand normalized to dense KV8 attention. (b) Stage-wise per-head and cross-head token retention on ChatGLM3-6B-32K/TREC.}
\label{fig:memory-traffic}\label{fig:trec-pruning}
\end{minipage}\hfill
\begin{minipage}[t]{.39\textwidth}\centering
\includegraphics[width=\linewidth]{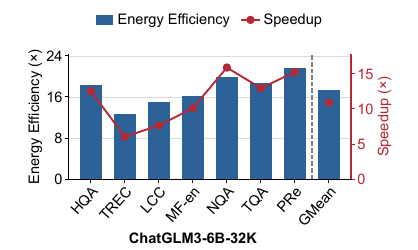}\par
\captionof{figure}{Energy efficiency and speedup of THiS over Sanger.}
\label{fig:accelerator_comparison}
\end{minipage}
\end{figure*}

Fig.~\ref{fig:memory-traffic} reports two measures of data demand, both normalized to the full KV8 data of a head. Per-head demand measures the data required by one head using THiS. Cross-head demand measures the total data required by all heads sharing a KV head, counting reused K/V data only once. Per-head demand is only 12.96\%, demonstrating high pruning effectiveness. Cross-head demand is only 2.17$\times$ the per-head demand, far below the number of heads sharing a KV head. Excluding block-extrema metadata, the K/V-only ratio is 2.55$\times$.

Fig.~\ref{fig:trec-pruning}(b) shows per-head and cross-head token retention across pruning stages. The gap between the curves indicates the additional K data required across heads. At early stages, substantial token overlap keeps the cross-head-to-per-head ratio low. As pruning progresses, this ratio increases but reaches only 7.34$\times$, far below the 16 heads sharing a KV head. Final per-head and cross-head retention rates are 2.74\% and 20.11\%, respectively.

%% file: sections/05-hardware-performance.tex
\subsection{Hardware Architecture Performance}
\label{sec:hardware-performance}

\textbf{Comparison with Sanger.}
THiS significantly outperforms Sanger (Fig.~\ref{fig:accelerator_comparison}).
Sanger lacks tile-level reuse, resulting in redundant K loading.
THiS eliminates redundant accesses through tile-level cross-head K reuse,
reducing memory stalls and improving PE utilization. Additionally, token-level
pruning reduces unnecessary K accesses and computation through high-bit
partial-sum reuse, while block-level filtering further reduces token-screening
overhead. Together, these optimizations enable THiS to achieve
10.91$\times$ speedup and 17.26$\times$ higher energy efficiency over Sanger.

%% file: sections/06-conclusion.tex
\section{Conclusion}\label{sec:conclusion}

We propose THiS, an algorithm--architecture co-design for efficient sparse GQA acceleration in LLMs. By combining tile-major execution with hierarchical block-level filtering and token-level pruning, THiS enables efficient cross-head K reuse while reducing memory accesses and computation. Compared with Sanger, THiS achieves 10.91$\times$ speedup and 17.26$\times$ higher energy efficiency.